\documentclass[runningheads]{llncs}
\usepackage[T1]{fontenc}
\usepackage{xcolor}

\usepackage{newtxtext}       %
\usepackage[varvw]{newtxmath}       
\usepackage{graphicx}
\usepackage{gensymb}
\begin{document}
\title{Quantifying Pancreatic Network Co-alignment Using Varifold Angles}
%
%
\author{Elodie Maignant\inst{1}
\and
Drysia Dileep\inst{2}
\and
Pablo Delgado-Rodriguez\inst{1}
\and
Pia Nyeng \inst{2}
\and 
Anna Calissano \inst{3}
}
\authorrunning{Maignant et al.}
\institute{Department of Computer Science, DTU
\email{\{elomai,pdero\}@dtu.dk}\\
\and
 Department of Science and Environment
Molecular and Medical Biology, Roskilde University\\
\email{\{pnyeng,ddileep\}@ruc.dk}
\and 
Department of Statistical Science, UCL
\email{a.calissano@ucl.ac.uk}
}
\maketitle              
\begin{abstract}
Understanding the embryonic development of the pancreas is key to identifying the mechanisms underlying pancreatic congenital diseases. The pancreas contains three anatomical networks: a ductal network, a vascular network, and an intrinsic neural network, each of which serves a different function, yet interacting with the others. In this article, we wish to address the biological hypothesis that these networks coordinate their growth by mutually guided orientation of branches within the expanding tissue. To this end, we quantify the spatial co-alignment of the networks over embryonic developmental time. We introduce a new measure of the angle between two such networks, adapting varifold metrics -- originally proposed to quantify similarity between curves. We apply this measure to high-resolution three-dimensional microscopic images of the embryonic mouse pancreas at different stages of development, from which we have extracted the network structures. The results suggest neither co-alignment nor misalignment of the pancreatic networks at the global scale. However, the proportion of pancreatic sub-regions where the networks co-align remains stable over developmental time, even as the networks grow and their structure changes.
\end{abstract}
\section{Introduction}
\begin{figure}
    \centering
    \vspace{.1cm}
    \includegraphics[width=0.9\linewidth]{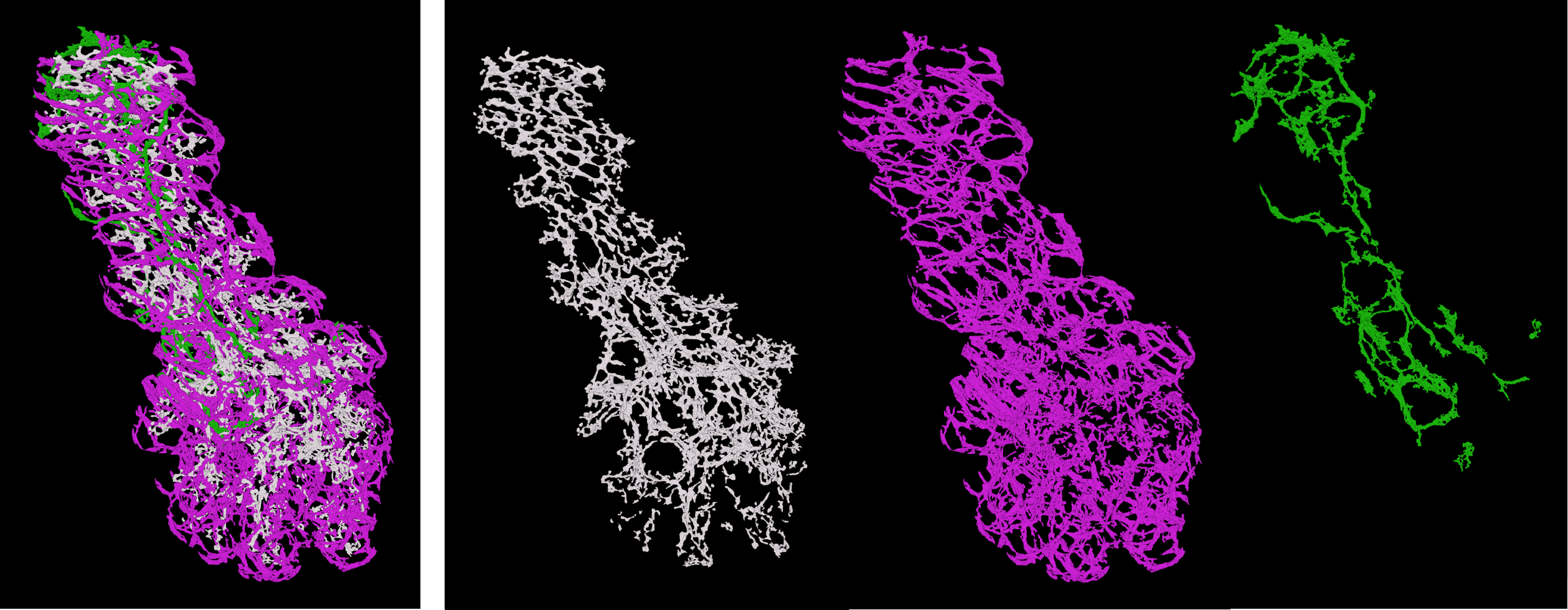}
    \caption{The three segmented pancreatic networks at embryonic day E13.5. From left to right: intertwined networks, ductal (gray), vascular (magenta), and neural (green) network.}
    \label{fig:channels}   
\end{figure}

The pancreas is a complex organ that regulates several vital functions of the body. Its embryonic development is shaped by the interactions of three biological networks: the ductal network, the vascular system, and the neural network (see Figure~\ref{fig:channels}). The ducts provide the structural framework of the developing pancreas and transport digestive enzymes from the pancreas to the intestine. During development, the ductal trunk epithelium also contains progenitor cells that can differentiate into endocrine cells, which are responsible for the production and secretion of hormones into the vascular network. The neural network, in turn, regulates how these cells release hormones. Finally, the vascular network supplies oxygen and nutrients to surrounding tissues and facilitates the release of hormones secreted by endocrine cells into the circulation, enabling the regulation of blood glucose levels. To identify the developmental mechanisms underlying congenital pancreatic diseases, it is important to understand how these three networks coordinate their growth. Several studies have focused on the development of each of the ductal, vascular, and neural networks individually. These studies have already proven useful for better understanding cellular differentiation, tissue organization, and pancreatic morphogenesis, as well as, subsequently, the onset of congenital diseases \cite{toma2024perivascular,agerskov2024innervation}. However, to date, few studies have examined the coordinated development of the three pancreatic networks together. Noteworthy is a study that investigates the threading of these networks~\cite{raichenko2026topological}.

In this article, we wish to address another biological hypothesis, according to which the three pancreatic networks coordinate their growth through a mutually guided orientation of their branches within the expanding tissue. Indeed, the phenomenon whereby two or more anatomical networks co-align as they grow has already been highlighted in other organs. This phenomenon is well described, for example, in the brain, where neurovascular contacts have been shown to regulate 3D vascular growth orientation in the embryo through a mechanism that depends on the stress sensitive channel PIEZO2~\cite{toma2024perivascular}. Postnatal brain vascularization unfolds in three distinct phases, which are also coordinated with neuronal maturation~\cite{delaunoit2026spatiotemporal}.
\medbreak
In order to address this biological hypothesis from a quantitative perspective, meaning to quantify the co-alignment between two spatial networks (e.g., the vascular and the neural networks), we shall define a measure of the angle between two such objects. To the best of our knowledge, there is currently no well-defined notion of an angle between two spatial networks, unlike between two curves. Nevertheless, a spatial network can be viewed as a set of 3D curves (see Figure~\ref{fig:channels}). The angle between two curves can be defined in several ways, the most traditional being the angle formed by their tangent directions at the point of intersection, a well-established notion in differential geometry~\cite{docarmo2016differential}. In our case, such intersections do not occur in principle. In this case, the angle between two curves can be measured as the average angle between the tangents to the curves at corresponding points~\cite{liu2010fast}. To some extent, several similarity measures between curves introduced in the context of shape analysis also take into account the angle or the scalar product between corresponding tangents to the curves, as is the case with elastic metrics~\cite{srivastava2011shape} and varifold metrics~\cite{charon2013varifold}. Both measures have subsequently been extended to similarity measures between spatial networks~\cite{antonsanti2021partial,sukurdeep2022variational,bal2024statistical}.
\medbreak
Among the different similarity measures for curves or networks available in the literature that most closely resemble an angle measure, varifold metrics offer the significant advantage of being relatively efficient to compute. In this article, we then adapt these metrics into an explicit angle measure between two spatial networks. We apply the newly defined measure to quantify the co-alignment of the ductal, vascular, and neural networks in 3D confocal microscopy images of embryonic mouse pancreases collected at three stages of development: embryonic days (E) E12.5, E13.4, and E14.5.
\medbreak
The article is organized as follows. In Section~\ref{sec:met}, we introduce the varifold representation of a spatial network and we define the angle between two spatial networks represented as varifolds.In Section~\ref{sec:data}, we describe the dataset used in this article and detail the preprocessing steps required to extract the three pancreatic spatial networks from the confocal microscopy images. In Section~\ref{sec:exp}, we describe the experiments carried out to address the initial biological hypothesis using the angle measure defined in Section~\ref{sec:met}, and then discuss the results of these experiments as well as the biological insights that can be drawn regarding the coordination of pancreatic networks during development.

\section{Method}
\label{sec:met}
\begin{figure}
    \centering
    \includegraphics[width=0.9\linewidth]{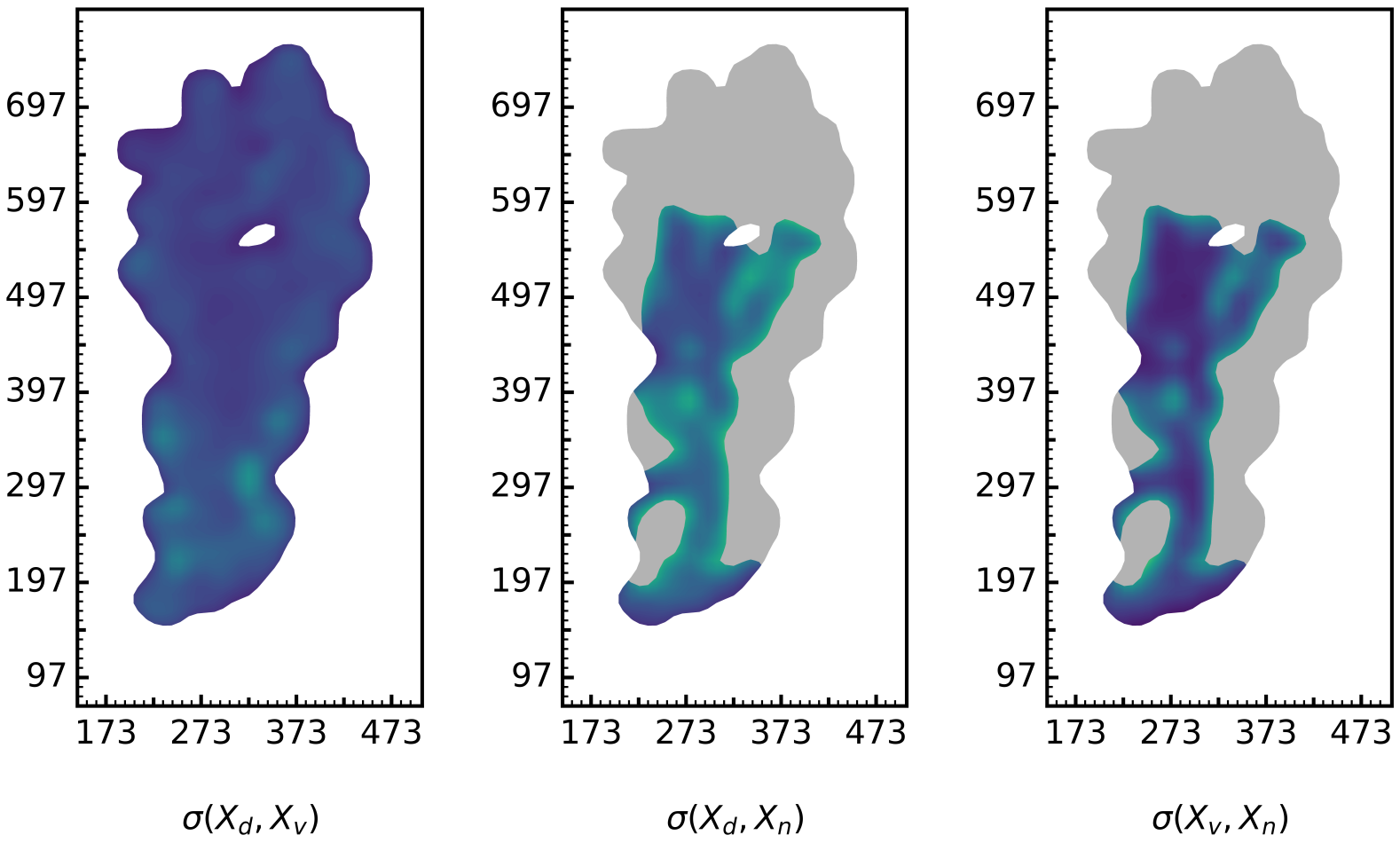}
    \caption{Local value of the distance $\sigma$ for each pair of pancreatic networks. From left to right: distance between the ductal and the vascular networks, distance between the ductal and the neural networks, distance between the vascular and the neural networks. The shape visualized in each of three figures correspond to a 2D slice of the pancreas along its smallest dimension. Large distances are displayed in green while small distances are displayed in green. Gray areas indicate the absence of one of the two networks compared in the corresponding region of the pancreas.}
    \label{fig:sigma}   
\end{figure}

Varifold metrics were first introduced for the comparison of non-oriented curves in a parametrization-free yet computationally efficient way ~\cite{charon2013varifold}, where traditional similarity measures between curves require either a parameterization or an initial registration step~\cite{srivastava2011shape}.
These metrics rely on the so-called \emph{varifold} representation of a curve, defined as the measure on $\mathbb{R}^3 \times G_{1,3}$ obtained by integrating, along the curve, the Dirac mass at each point of the curve paired with its tangent line. This representation is, by construction, independent of any initial parameterization of the curve. Given such a representation, the set of 3D curves can then be equipped with a Hilbert structure by evaluating the corresponding measures on a reproducing kernel Hilbert space (RKHS) $W$ of test functions on $\mathbb{R}^3 \times G_{1,3}$. The reproducing kernel of $W$ is chosen to be the product of a kernel on the space of positions $\mathbb{R}^3$ (typically a Gaussian kernel) and a kernel on the space of directions $G_{1,3}$ (typically the Cauchy–Binet kernel). The dual metric between two curves $X$ and $Y$, represented by the varifolds $\mu_{X}$ and $\mu_{Y}$ respectively, then writes as
\begin{equation}
\langle \mu_{X}, \mu_{Y}\rangle_{W^\ast} = \iint_{X \times Y} e^{-\frac{\|x - y\|^2}{\sigma^2}} \langle\vec{t}(x) , \vec{t}(y) \rangle^2 d\ell(x)d\ell(y),
\end{equation}
where $\vec{t}(x)$ denotes the unit tangent vector to the curve $X$ at the point $x$. It is oriented according to the curve's default parameterization, but the Cauchy-Binet kernel itself is invariant to orientation. 
\medbreak
This metric can be interpreted as a measure of the co-alignment between the two curves. Indeed, the kernel $\langle\vec{t}(x) , \vec{t}(y) \rangle^2$ is the squared cosine of the angle between $\vec{t}(x)$ and $\vec{t}(y)$, and thus, quantifies the degree of parallelism between the curves. The kernel on the space of positions, on the other hand, measures the proximity between the two curves, such that the varifold metric between two curves reads as the cumulative squared cosine similarity between the two curves under soft correspondence.
\medbreak
This construction extends naturally to spatial networks~\cite{antonsanti2021partial,sukurdeep2022variational}. Let two such networks be given in the form of two collections $X=\bigcup_iX_i$ and $Y=\bigcup_jY_j$ of 3D curves, then the varifold metric between $X$ and $Y$ is
\begin{equation}
\langle \mu_{X}, \mu_{Y}\rangle_{W^\ast} = \sum_i\sum_j\iint_{X_i \times Y_j} e^{-\frac{\|x - y\|^2}{\sigma^2}} \langle\vec{t}(x) , \vec{t}(y) \rangle^2 d\ell(x)d\ell(y).
\end{equation}
\medbreak
In the context of shape analysis, the varifold metric between two curves or spatial networks is evaluated only after the two objects have been superimposed as closely as possible via a rigid transformation (rotation, reflection, translation), so as to measure the similarity of the two objects independently of their embedding in 3D. The parameter $\sigma$ is then chosen to be just large enough so that the metric is robust to noise that might introduce variability between two optimally superimposed curves (for example, sampling or segmentation noise). In our case, however, we wish to measure the co-alignment of two spatial networks rather than their similarity, and taking into account their original spatial orientation (as in Figure~\ref{fig:channels}). Therefore, superimposing such two networks by rotation or reflection is not relevant. Moreover, two perfectly co-aligned networks are not necessarily superimposable under a translation. Consequently, applying the approach just described is inadequate. However, we still wish to measure the co-alignment of two spatial networks independently of their relative distance. We propose adjusting the parameter $\sigma$ precisely according to their relative spatial distance (see Figure~\ref{fig:sigma}). When comparing two spatial networks, we set $\sigma$ to the smaller of their two directed average Hausdorff distances
\begin{equation}
    \sigma(X, Y) = \min\Big( \frac{1}{\ell(X)}\int_X \inf_Y d(x, y) d\ell(x), \frac{1}{\ell(Y)}\int_Y \inf_X(d(y, x) d\ell(y)\Big).
\end{equation}

The ductal, vascular, and neural networks of the pancreas do not have the same number of nodes nor edges (see Figure~\ref{fig:channels}. In this case, the smaller of the two networks compared may align only to a subset of the larger one. To account for this scenario, we rely on the partial matching framework ~\cite{antonsanti2021partial}, in which they adapt the varifold metric into a dissimilarity measure specifically designed to quantify the inclusion of a set of curves $X$ within another $Y$
\begin{equation}
\begin{aligned}
\Delta(X, Y) = \sum_i\int_{X_i} \max\Big(0, \sum_j&\int_{X_j} e^{-\frac{\|x - x'\|^2}{\sigma(X, Y)^2}} \langle\vec{t}(x) , \vec{t}(x') \rangle^2 d\ell(x') \\ &- \sum_j\int_{Y_j} e^{-\frac{\|x - y\|^2}{\sigma(X, Y)^2}} \langle\vec{t}(x) , \vec{t}(y) \rangle^2 d\ell(y)\Big)d\ell(x).
\end{aligned}
\end{equation}
If the right-hand term in the max function is positive for all $x\in X$, then this dissimilarity can simply be written as $\langle \mu_{X}, \mu_X - \mu_{Y}\rangle_{W^\ast}$, which vanishes if $X \subset Y$ (and if $\sigma$ is sufficiently small). This term becomes negative for a point $x \in X$ whenever the network $X$ is more similar to the network $Y$ than to itself in the neighborhood of $x$. This occurs in particular if $Y$ consists of several similar segments in the same neighborhood (for example, if $Y$ folds back onto itself or if it forms parallel branches) -- a phenomenon the authors refer to as \emph{overrated match}, in which the varifold metric would overestimate the similarity between $X$ and $Y$. In order to obtain a measure of the co-alignment between two networks rather than their co-orthogonality, we ultimately consider $\|\mu_X\|_{W^*} - \Delta(X, Y)$.
\medbreak
Based on our interpretation of the varifold metric between two networks -- and of its partial matching variant ~\cite{antonsanti2021partial} -- as their cumulative squared cosine similarity, we define the \emph{varifold angle} between two spatial networks.
\begin{definition}[Varifold angle]
Let $X$ and $Y$ be two spatial networks. The varifold angle between $X$ and $Y$ is defined as
    \begin{equation}
    \alpha(X, Y) = \min\Big(\arccos\sqrt{1 - \frac{\Delta(X, Y)}{\|\mu_{X}\|_{W^*}^2}}, \arccos\sqrt{1 - \frac{\Delta(Y, X)}{\|\mu_{Y}\|_{W^*}^2}}\Big).
    \end{equation}
Note that the arc cosine does indeed take values between 0 and 1.
\end{definition}
 In practice, a spatial network is discretized into piecewise linear curves, and its position is described by the midpoint of each line segment, paired with the segment’s direction. All integrals in the above formulas then become sums.

\section{Dataset}
\label{sec:data}
\subsection{Sample preparation and whole-mount immunofluorescence staining}
The dataset consists of three-dimensional (3D) confocal microscopy images of embryonic mouse pancreata collected at three developmental stages: embryonic days (E) E12.5 (2 samples), E13.5 (2 samples), and E14.5 (2 samples). All breeding and experimental procedures were approved by the Danish Animal Experiments Inspectorate for mice housed at the Department for Experimental Medicine, University of Copenhagen. The tissue preparation and staining were conducted at Roskilde University. Dissection of the embryonic pancreas was carried out along with the stomach and part of the duodenum in a sterile petri dish with phosphate-buffered saline (PBS) solution. These samples were fixed overnight in 4\% paraformaldehyde at room temperature (RT) followed by dehydration through graded methanol series in 0.1\% PBST (PBS containing Tween 20) and stored at -20\degree C. For the staining, samples were bleached in Dent’s bleach (30\% H$_2$O$_2$:DMSO:MeOH, 1:1:4) for up to 2 hours at RT, rehydrated, and blocked for 2 hours with a blocking solution containing donkey serum. We used primary antibodies for 1:500 dilution anti-MUC1 (Invitrogen, MA5-11202), anti-PECAM (Bio-Techne, AF3628-SP), and anti-GAP-43 (Abcam, ab16053), for labelling pancreatic ducts, blood vessels, and neurons, respectively.  Samples were incubated with a solution of mixed diluted primary antibodies for 48-64h at 4\degree C and washed four times for 1h each in 0.1\% PBST before incubation with secondary antibodies. Samples were incubated overnight at 4\degree C with Rhodamine Red-X-conjugated donkey anti-goat IgG (705-295-003), washed with 0.1\% PBST, and incubated the following day with Alexa Fluor 488-conjugated donkey anti-rabbit IgG Fab fragment (711-547-003) and Alexa Fluor 647-conjugated goat anti-Armenian hamster IgG (127-605-160) (all Jackson ImmunoResearch; 1:1000 dilution). Subsequently, stained tissues were washed for 20min four times each in 0.1\% PBST and dehydrated through graded methanol. Following an established protocol~\cite{jackson2026real}, samples were cleared in benzyl alcohol:benzyl benzoate (BABB, 1:2) solution and mounted in BABB on cavity slides with No. 1.5 coverslips.

\subsection{Image acquisition, segmentation and skeletonization}
We used a Zeiss LSM 780 inverted line scanning confocal microscope equipped with a 25X/0.8 NA glycerol-immersion objective to image whole-mount preparations of the dorsal pancreatic lobes from fixed E12.5, E13.5, and E14.5 samples (2 each). Images were captured with a voxel size of $0.3321\times0.3321\times1.4\mu$m ($X\times Y\times Z$), as mosaic tiles with 10\% overlap between adjacent tiles to cover the entire tissue.  Using the stitching module in ZEN Black, the tiles of fields of view were stitched into 3D image volumes and converted to Imaris (ims) format. To improve signal quality, images were preprocessed in Imaris 10.1.1, followed by semi-automated segmentation of each biological network separately for pancreatic ducts (MUC1), blood vessels (PECAM), and neuronal structures (GAP-43). These segmentation surfaces were manually corrected for missing or incorrectly segmented regions in Imaris against the original fluorescence images by a domain expert. 
\medbreak
The final corrected masks were exported as 3D binary .tif files and used to generate the skeletons using the method described by Lee et al.~\cite{lee1994building}, an iterative parallel thinning method. Border voxels are iteratively peeled away, deleting only those whose removal does not alter topology -- no disconnections, new holes, or filled cavities. This check is done locally in a $3\times3\times3$ voxels neighborhood. Each iteration cycles through six sub-iterations (one per face direction), deleting eligible border voxels. The process repeats until nothing can be removed, leaving a skeleton topologically equivalent to the original object.

%

\section{Experiments and Results}
\label{sec:exp}
\begin{figure}[!ht]
    \centering
    \includegraphics[width=1.\linewidth]{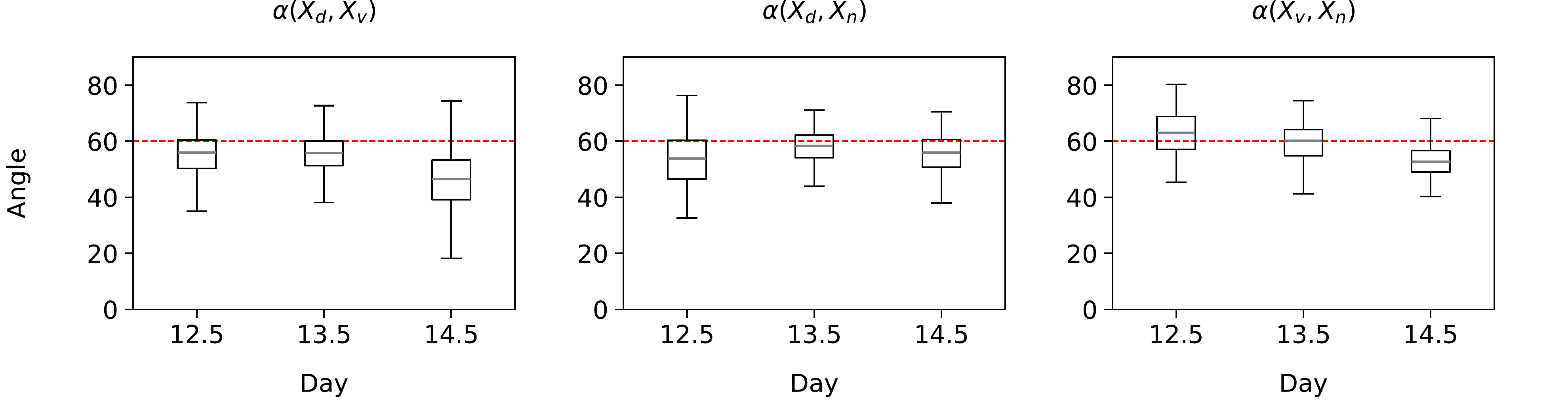}
    \caption{Angle distribution between the ductal and the vascular sub-networks, between the ductal and the neural sub-network, and between the vascular and the neural sub-networks (from left to right) across patches at E12.5, E13.5 and E14.5. The red dotted line indicates the median angle between two random lines in 3D.}
    \label{fig:angle}   
\end{figure}

\begin{figure}[!h]
    \centering
    \vspace{.6cm}
    \includegraphics[width=.85\linewidth]{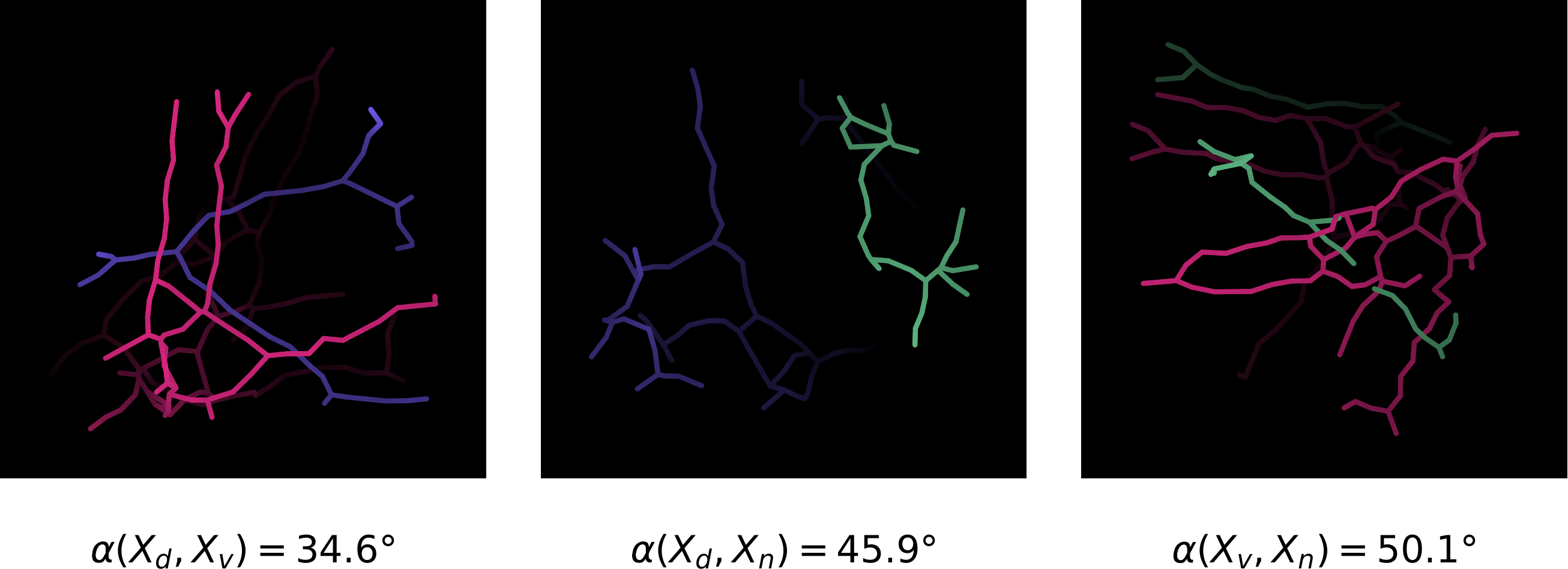}
    \caption{Selected patches at E13.5 displaying high co-alignment between the ductal and vascular networks, the ductal and neural networks, and the vascular and neural networks (from left to right).}
    \label{fig:patches}   
\end{figure}

\begin{figure}[!ht]
    \centering
    \includegraphics[width=1.\linewidth]{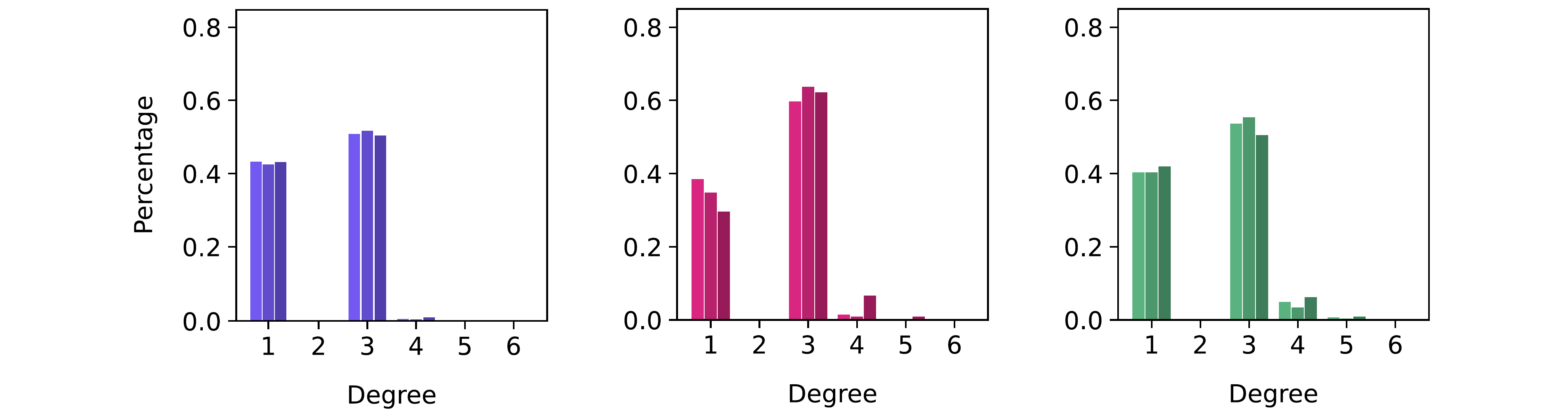}
    \caption{Node degree distribution of the vascular, ductal and neural networks (from top to bottom). Each subplot features the node degree distribution of the corresponding network at E12.5 (lighter nuance), E13.5 (intermediate nuance), and E14.5 (darker nuance).}
    \label{fig:degree}   
\end{figure}

\begin{figure}[!h]
    \centering
    \vspace{.2cm}
    \includegraphics[width=1.\linewidth]{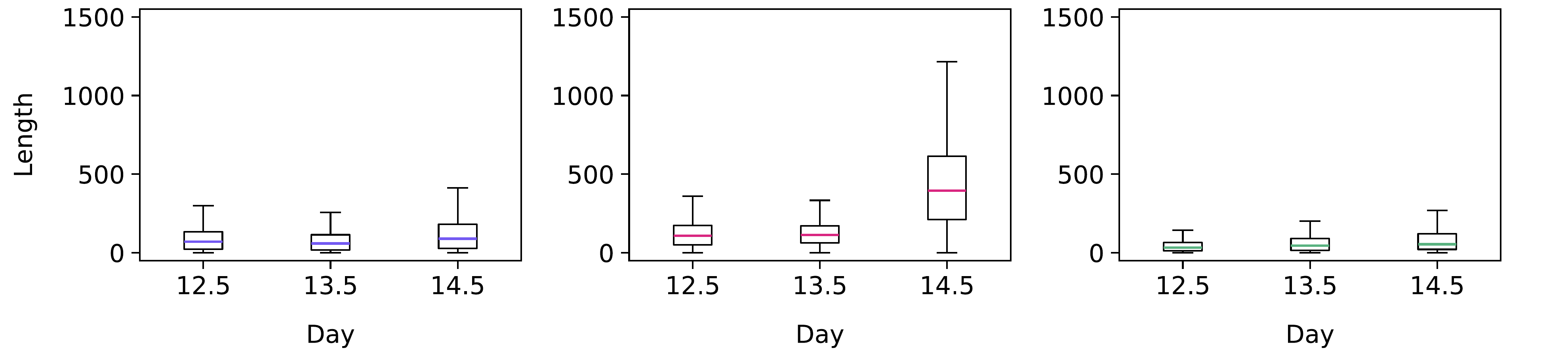}
    \caption{Sub-network length distribution of the ductal, vascular, and neural networks (from left to right).}
    \label{fig:density}   
\end{figure}

\begin{figure}[!h]
    \centering
    \vspace{-.5cm}
    \includegraphics[width=1.\linewidth]{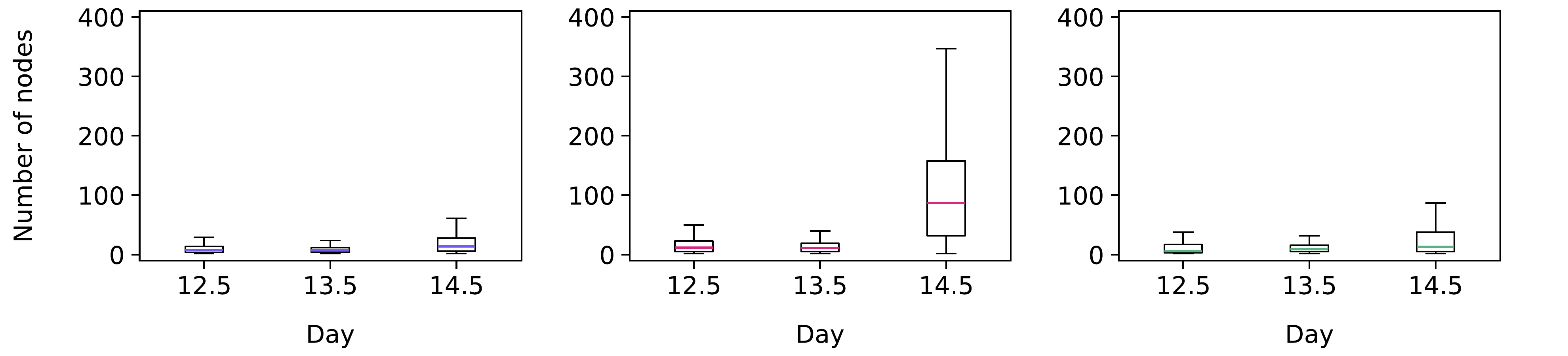}
    \caption{Distribution of the number of branching nodes per patch in the ductal, vascular, and neural networks (from left to right).}
    \label{fig:branching}   
\end{figure}

Coming back to our initial objective, namely to quantify the co-alignment of pancreatic networks during embryonic development, we apply the varifold angle to the preprocessed dataset and analyze its evolution over the three consecutive embryonic days sampled. We contrast these measurements with 5 network statistics that characterize the evolution of the geometry and topology of pancreatic networks during embryonic development: length, node degree (Figure~\ref{fig:degree}), edge length (Figure~\ref{fig:degree}), density (Figure~\ref{fig:density}), and branching density (Figure~\ref{fig:branching}).
\medbreak
Rather than computing a single angle between any two of the three networks per sample, we first divide a sample into regular, overlapping cubic patches of size 30$\mu$m, spaced every 15$\mu$m in all three directions. Each of these patches delineates a ductal, vascular, and neural sub-network. By doing so, we achieve a statistically significant number of networks to compare. Within each patch, we then compute the varifold angle between any two of the three subnetworks, and group the resulting values into a single distribution for each pair of networks and each embryonic day (see Figure~\ref{fig:angle}). To visually assess that the varifold angle accurately quantifies the co-alignment of the networks, we examine patches where the measured angle is small (see Figure~\ref{fig:patches}). As a preliminary step, we exclude from the angle distributions all patches that do not contain the subnetworks to be compared or that contain only short sub-networks (shorter than 60$\mu$m). Short networks artificially yield a low varifold angle independently of their direction, particularly if the parameter $\sigma$ is large. Furthermore, the skeletonization procedure introduces artifacts: particularly thick segments of the segmentation mask -- from which it is very difficult to extract a main median axis -- are rendered as excessively branched networks, such that these cover the segmented volume, a structure that, however, has no real significance. We exclude all patches containing such artifacts.

\begin{figure}[!h]
    \centering
    \vspace{.4cm}
    \includegraphics[width=0.9\linewidth]{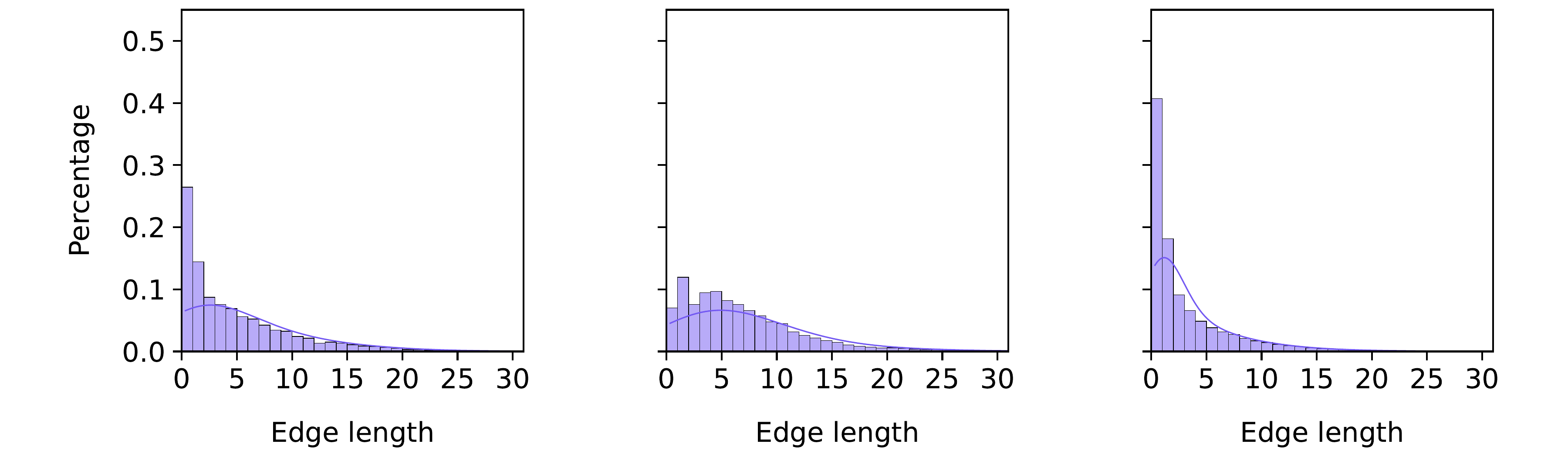}\\
    \vspace{.3cm}
    \includegraphics[width=0.9\linewidth]{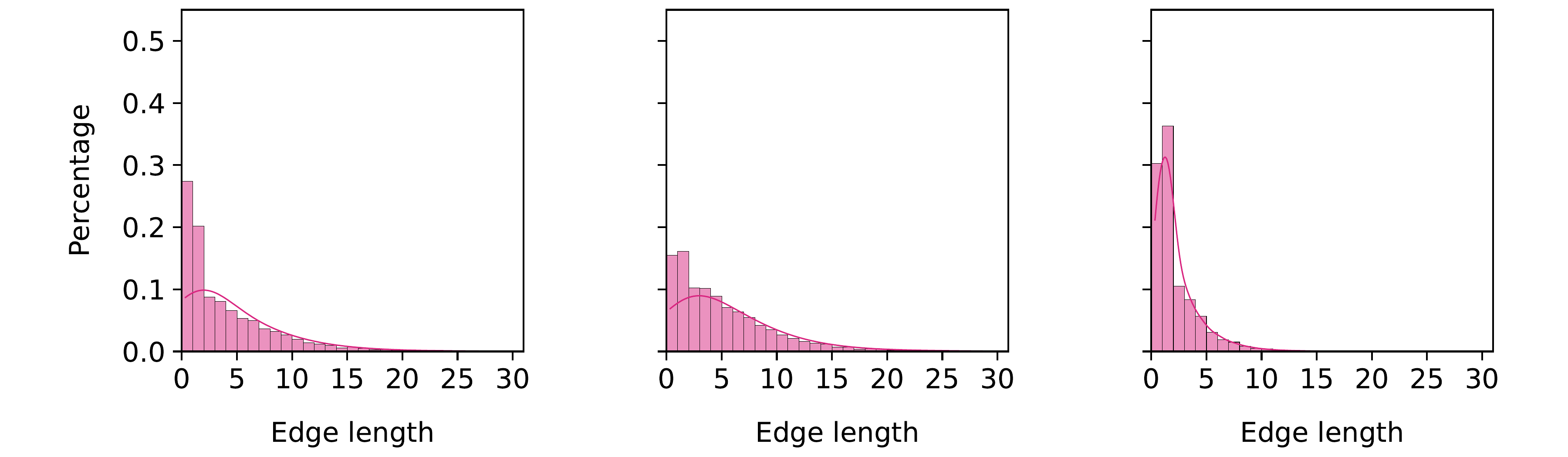}\\
    \vspace{.3cm}
    \includegraphics[width=0.9\linewidth]{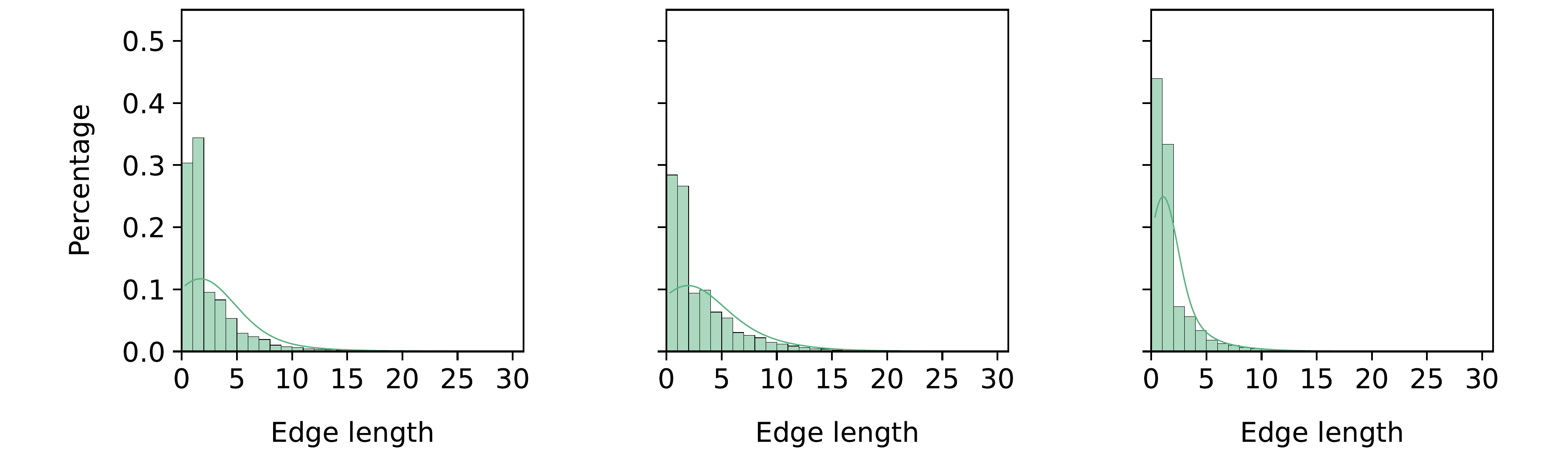}
    \caption{Edge length distribution of the vascular, ductal and neural networks (from top to bottom).}
    \label{fig:length}  
\end{figure}

\medbreak
With the exception of the ductal and vascular networks at E14.5, each pair of networks shows a stable angle distribution ranging from $30\degree$ to $80\degree$ throughout the three consecutive days of development (E12.5 to E14.5). Such a distribution is close to that of the angle between two random lines in 3D, whose probability density function is equal to the sine function~\cite{absil2006largest}, yielding a median of $60\degree$ (indicated in red in Figure~\ref{fig:angle}) and lower and upper quartiles of $41.4\degree$ and $75.5\degree$. Thus, the measured angle distributions indicate neither alignment nor misalignment at a global scale. Nevertheless, we observe that the local angle of each pair of networks maintains a stable distribution across patches from E12.5 to E14.5 (except for that between the ductal and vascular networks at E14.5). In contrast, all three networks grow over development time (from a total length of 30,237$\mu$m to 46,963$\mu$m to 456,363 $\mu$m for the vascular network, from 14,602$\mu$m to 19,006$\mu$m to 111,147$\mu$m for the ductal network, and from 3,432$\mu$m to 6,192$\mu$m to 47,357$\mu$m for the neural network) as well as go through structural changes (the vascular and neural networks are increasingly branching as illustrated in Figure~\ref{fig:degree}, while the ductal and  the vascular networks are decreasing in scale, specifically they are forming increasingly smaller branches as reported in Figure~\ref{fig:length}).

\begin{figure}[!h]
    \centering
    \vspace{-.5cm}
    \colorbox{black}{\includegraphics[width=.24\linewidth]{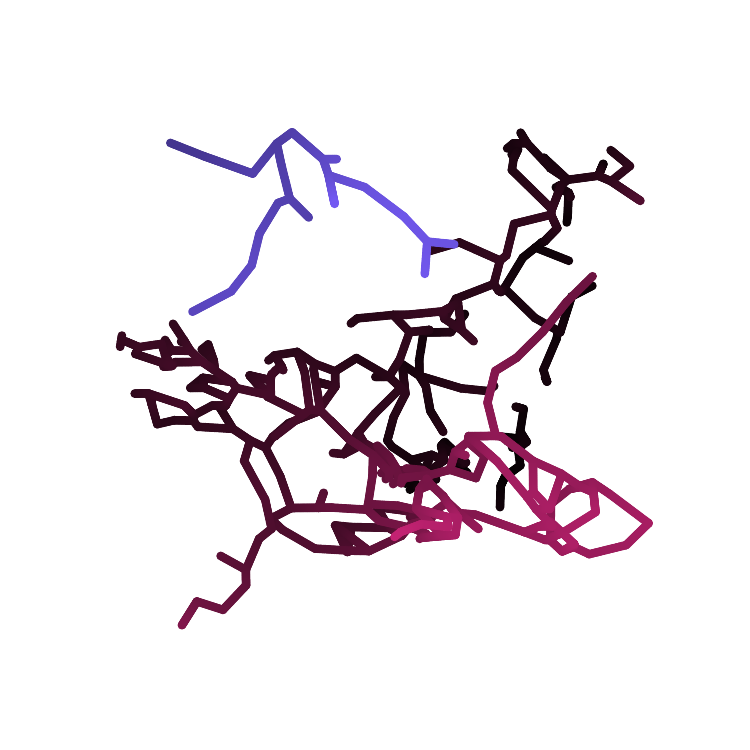}}
    \vspace{.2cm}
    \caption{A patch where the vascular network (magenta) is highly dense and branched, while the ductal network (violet) is short and elongated.}
    \label{fig:surface}   
    \vspace{-.6cm}
\end{figure}

\medbreak
We now discuss the sudden decrease in the angle between the ductal network and the vascular network observed at E14.5. This phenomenon can be explained by the significant change in the structure of the vascular network at E14.5, as it becomes markedly denser and more branched (see Figures~\ref{fig:density}~and~\ref{fig:branching}). The densification of the vascular network is biologically driven: the vascular network needs to increase the number of its branches to maximize its coverage of the pancreas and, in doing so, minimize its distance to any pancreatic cell (which, at this stage, are mainly ductal cells), in order to supply all cells with oxygen and nutrition. In patches where the vascular network is the densest and most branched, the corresponding sub-network delineated consist in branches extending in many different directions (see Figure~\ref{fig:surface}). Consequently, the angle measured between one such network and another is expected to be smaller, particularly if the second sub-network being compared is more elongated, which is notably the case for ductal sub-networks, as supported by the low density of branching nodes in the ductal network at all three days of development (see Figure~\ref{fig:branching}). Indeed, while the median between two random lines of $\mathbb{R}^3$ is $60\degree$, the median angle between a random line and a random surface of $\mathbb{R}^3$ -- which should roughly model a multidirectional vascular sub-network -- is $30\degree$.

\section{Conclusion}
In this article, we introduce a new measure of the angle between two spatial networks, which we apply to the quantification of pancreatic network co-alignment during embryonic development. We show that there is neither co-alignment nor misalignment at a global scale, but that the local angle of any pair of networks maintains its distribution across patches over developmental time, even as the networks grow and undergo topological and geometric changes.
\medbreak
In future work, we will then investigate whether there exist an underlying spatial pattern in co-alignment, and if so, wether the pancreatic networks maintain such a spatial pattern during embryonic development, as the temporal stability of the angle distribution of each pair of networks across patches suggests.

\bibliographystyle{splncs04}
\bibliography{references}

\end{document}